\documentclass[pdflatex,sn-basic,Numbered]{sn-jnl}

\usepackage{graphicx}
\usepackage{multirow}
\usepackage{amsmath,amssymb,amsfonts}
\usepackage{booktabs}
\usepackage{array}
\usepackage{xcolor}
\usepackage{textcomp}
\usepackage{placeins}

\hypersetup{bookmarksdepth=2}
\begin{document}

\title{Accessible History, Execution Strategy, and Training Energy of Recurrent Attention}

\author*[1,2]{\fnm{Imane} \sur{Ettifouri}}
\email{imane\_ettifouri@um5.ac.ma}

\author[1]{\fnm{Mostapha} \sur{Zbakh}}
\email{m.zbakh@um5r.ac.ma}

\author[2]{\fnm{Claude} \sur{Tadonki}}
\email{claude.tadonki@mines-paristech.fr}

\affil[1]{%
\orgdiv{National School of Computer Science and Systems Analysis (ENSIAS)},
\orgname{Mohammed V University in Rabat},
\orgaddress{\city{Rabat}, \country{Morocco}}}

\affil[2]{%
\orgdiv{Centre de Recherche en Informatique (CRI)},
\orgname{MINES Paris -- PSL},
\orgaddress{\city{Fontainebleau}, \country{France}}}

\abstract{%
Restricting attention history reduces attended work, but training-energy savings depend on execution and operating conditions. We compare full-history recurrent attention with a 64-state window on V100 and A100 nodes using physical node measurements, correctness-checked implementations, and fixed-budget language-model training. Dedicated-wattmeter sweeps show 3.11--3.57-fold growth in full-history energy per token between lengths 64 and 512. In separate power-distribution-unit (PDU) controls at length 512, the window reduces eager energy by 51.2\% and 60.8\%, respectively. Buffered-saved execution gives observed mean reductions of 2.3\% and 3.1\%; V100 session-anchor variation reaches 13.9\%, preventing a session-independent small-saving claim. Memory benefits depend on the backward strategy; batching and concurrent node use reduce energy per useful token. The results show that large eager savings do not transfer unchanged to buffered execution in this tested regime. Fixed-budget quality results provide context without establishing convergence or a session-independent training-energy advantage.
}


\maketitle

\section{Introduction}\label{sec:introduction}

Energy efficiency in machine learning concerns the electrical cost of obtaining useful predictions, alongside accuracy and execution time. Green AI motivates reporting these quantities together \cite{Schwartz2020GreenAI}, and empirical studies show that similar predictive performance can require substantially different energy \cite{Brownlee2021AccuracyEnergy,Fischer2023EnergyFramework}. On an accelerator node, that cost depends on both
the model and the way its computation uses memory,
processors, and the surrounding system
\cite{Ettifouri2024HPC}.

Sequence models make this interaction particularly visible. Long short-term memory (LSTM) networks propagate state recurrently \cite{Hochreiter1997LSTM}, whereas Transformers expose parallel work across sequence positions \cite{Vaswani2017Attention}. Recurrent attention combines a recurrent update with access to stored states. The LSTMN model of Cheng et al.~\cite{Cheng2016LSTMN} attends over explicit hidden and memory tapes; restricting the accessible history reduces the states scored at each step while preserving the cell and trainable parameters. This makes full-history LSTMN and its 64-state variant, LSTMN-W64, a controlled setting for studying the energy consequences of accessible history.

Less attended work does not by itself determine the electrical saving. Repeated history construction, retained backward intermediates, and sequential execution can dominate the observed cost. Reducing those overheads may therefore change the apparent advantage of a short attention window. Studies of efficient attention and performance--energy trade-offs demonstrate the importance of implementation and operating conditions \cite{Wu2024SWattention,Dolz2023PerformanceEnergy}; the question here is how these factors interact within the same recurrent-attention model during training.

We address this question through a controlled study on V100-SXM2 and A100-SXM4 compute nodes. We vary accessible history and execution strategy, measure whole-node energy and device power, and examine sequence length, training memory, batching, and node use. A common 20-epoch language-model protocol relates the implementation results to predictive quality, with LSTM and Transformer as contextual baselines. Our contributions are:
\begin{itemize}
\item A cross-platform characterization of recurrent-attention training cost that separates accessible history from its execution: 30 implementation conditions per platform compare eager execution, buffered storage with saved intermediates, and buffered storage with recomputation.
\item Evidence that the large eager window saving is implementation-dependent: at length 512 it exceeds 50\% on both platforms, whereas buffered execution gives observed mean differences of approximately 2--3\% in the tested regime. Memory, power, and throughput measurements explain the different operating points.
\item An evaluation of practical training cost that combines batch-size and node-use controls with three-seed, fixed-budget language-model results, reporting predictive quality, elapsed time, and energy within explicit measurement boundaries.
\end{itemize}

These experiments form one study of history access, execution, and useful work. The Supplementary Material (Online Resource~1) provides seed-level records, measurement validation, and supporting comparisons. Section~\ref{sec:related-work} positions the study; Section~\ref{sec:methodology} defines the models and protocol; Section~\ref{sec:results} reports the results; and Sections~\ref{sec:discussion} and \ref{sec:conclusion} discuss their implications and scope.

\section{Related work}\label{sec:related-work}
\subsection{Measured energy and execution efficiency}
\label{subsec:energy-measurement-related-work}
Systematic reporting connects energy consumption to the workload and its predictive outcome \cite{Henderson2020ReportingEnergyCarbon,Fischer2023EnergyFramework}. The computational cost of training also depends on the interaction between model characteristics
and the optimization strategy \cite{Ettifouri2026Gradient}. Runtime and operation count alone are insufficient: heterogeneous workloads can differ in power demand, utilization, and data movement \cite{Caspart2022PreciseEnergy,Sze2020TOPSWHarmful}. Dolz et al.~\cite{Dolz2023PerformanceEnergy} compare convolution implementations on ARM processors and show that performance and energy depend on the algorithm and operating configuration. Faqir-Rhazoui and Garc\'ia~\cite{Faqir2024SYCL} similarly evaluate execution and energy across programming backends and distinguish their measurement boundaries. These studies concern different workloads, but motivate implementation-specific measurement rather than assigning one energy cost to an algorithm.

The physical boundary is equally important. GPU telemetry and whole-node instruments cover different system components \cite{Arafa2020InstructionEnergy,Jay2023PowerMeters}; sensor sampling behavior can also affect device-energy estimates \cite{Yang2024NVIDIAPowerSensor}. Kwollect exposes physical infrastructure measurements on Grid'5000 \cite{Delamare2021Kwollect}. We use node energy as the primary cost of reserved compute resources and retain device telemetry as a separate attribution view.

Batch size and accelerator use provide additional operating choices \cite{Wang2020AIAccelerators,Mayaki2025PowerLaws,Foster2023GPUEnergy,You2023Zeus,Geissler2024PowerTraining}. At the distributed training level, controlled periodic
synchronization provides a complementary mechanism for improving computational efficiency by regulating communication frequency \cite{Ettifouri2027CPDP}. Lupo Pasini et al.~\cite{LupoPasini2025HydraGNN} relate large-scale graph-model training energy to model size, runtime, and GPU utilization. Inference studies also identify workload-dependent energy behavior \cite{Samsi2023WordsWatts,Fernandez2025EnergyLLMInference}. Our comparisons isolate accessible history at fixed batch size, then examine batching and concurrent node use separately.

\subsection{Attention history and memory organization}
\label{subsec:memory-models-related-work}
Cheng et al.~\cite{Cheng2016LSTMN} introduce recurrent attention over hidden and memory tapes with a prescribed memory span. Kerg et al.~\cite{Kerg2020RecurrenceAttention} analyze recurrence--attention trade-offs, while long-sequence benchmarks demonstrate that runtime and memory depend on attention organization beyond nominal complexity \cite{Zhang2023CAB}. Block-Recurrent Transformers \cite{Hutchins2022BlockRecurrent}, xLSTM \cite{Beck2024xLSTM}, Gated Slot Attention \cite{Zhang2024GSA}, and hybrid short-window attention \cite{Cabannes2026ShortWindow} use different bounded or recurrent representations. FARM instead targets memory-network hardware and inference power \cite{Challapalle2020FARM}.

Wu et al.~\cite{Wu2024SWattention} demonstrate how memory organization and parallel execution improve attention training on Sunway hardware. Their implementation differs from our recurrent model, but demonstrates the importance of realizing attention efficiently on hardware. Recent preprints by Tian et al. (arXiv:2507.07247v2) compare resource use across attention variants, while Chkir et al. (arXiv:2608.25096v1) examine context-dependent inference energy. Their different models and execution phases provide related context rather than direct numerical baselines.

We study the interaction between accessible history and execution within the same recurrent-attention cell. Physical node measurements connect implementation choices to throughput, allocated memory, and fixed-budget quality on two platforms.

\section{Experimental methodology}\label{sec:methodology}

\subsection{Study design and compute platforms}
\label{subsec:testbed}

Experiments are conducted at the Lyon site of the Grid'5000 research
infrastructure using two eight-GPU compute platforms from different
accelerator generations. The \texttt{gemini} platform contains two Intel
Xeon E5-2698 v4 processors with 20 physical cores per processor, 512~GiB of
host memory, and eight NVIDIA Tesla V100-SXM2 GPUs with 32~GB of device
memory each. The \texttt{sirius} platform contains two AMD EPYC 7742
processors with 64 physical cores per processor, 1~TiB of host memory, and
eight NVIDIA A100-SXM4 GPUs with 40~GB of device memory each.

We compare full history and W64 in execution benchmarks and fixed-budget training, with additional controls for batch size and concurrent work. Each experiment reserves a complete compute node exclusively. Reference and quality experiments use one GPU; the occupancy control additionally runs eight independent single-GPU workers. Exclusive reservation is required because the
physical wattmeter measures the complete node. The host system and the seven
inactive accelerators therefore remain part of the raw whole-node
measurement boundary. This choice is deliberate: the primary measurement
represents electrical energy at the boundary of the reserved HPC node rather
than an estimate of the active accelerator alone. Energy above the measured
idle baseline and NVML-reported GPU-board energy are reported separately for
attribution.

The experiments use PyTorch~2.5.1 with CUDA~12.1 and cuDNN~9.1 on both
platforms. Keeping the two systems at the same Grid'5000 site reduces changes
in the surrounding measurement infrastructure, but the V100 and A100 results
remain comparisons of two complete platforms whose CPUs, host memory, idle
power, and GPU generations differ.

\subsection{Models and accessible history}
\label{subsec:models}

Four sequence-model configurations are evaluated: a conventional LSTM
\cite{Hochreiter1997LSTM}, a full-history LSTMN configuration, the same
LSTMN configured with memory span $W=64$ (LSTMN-W64)
\cite{Cheng2016LSTMN}, and a Transformer contextual baseline
\cite{Vaswani2017Attention}. All models use 256-dimensional embeddings, a
hidden dimension of 256, and dropout of 0.1. The LSTM uses two recurrent
layers; both LSTMN configurations use one memory-augmented recurrent layer.

The implemented LSTMN follows the intra-recurrent attention formulation of
the original LSTMN model \cite{Cheng2016LSTMN}. Let $x_t$ denote the current input,
$h_i$ and $c_i$ the preceding hidden and memory states, and
$\mathcal{I}_t$ the set of states accessible at recurrent step $t$. The matrices $W_h$, $W_x$, $W_{\tilde h}$ and vector $v$ are trainable attention parameters. Attention
scores and normalized weights are

\begin{align}
a_i^t &= v^\top\tanh\!\left(W_h h_i + W_x x_t
        + W_{\tilde h}\tilde h_{t-1}\right),
        \qquad i\in\mathcal{I}_t, \\
s_i^t &= \frac{\exp(a_i^t)}
              {\sum_{j\in\mathcal{I}_t}\exp(a_j^t)}.
\label{eq:lstmn-attention}
\end{align}

The attended summaries of the hidden and memory tapes are

\begin{equation}
\begin{bmatrix}
\tilde h_t\\[1mm]
\tilde c_t
\end{bmatrix}
=
\sum_{i\in\mathcal{I}_t}s_i^t
\begin{bmatrix}
h_i\\[1mm]
c_i
\end{bmatrix},
\label{eq:lstmn-summary}
\end{equation}

The attended summaries enter the LSTMN recurrent update of Cheng et al.~\cite{Cheng2016LSTMN}; the intervention changes only the accessible set $\mathcal{I}_t$.

At the first recurrent step, the accessible history is empty and the
implementation initializes $\tilde h_1$ and $\tilde c_1$ to zero vectors.
For the full-history configuration,
$\mathcal{I}_t=\{1,\ldots,t-1\}$, so every preceding state in the evaluated
sequence is accessible. For LSTMN-W64,
$\mathcal{I}_t=\{\max(1,t-64),\ldots,t-1\}$, so at most the 64 most recent
states are scored. This uses the memory-span degree of freedom in the original LSTMN formulation. The two configurations use the same trainable parameterization
and recurrent cell, and differ only in accessible memory span.

In the implementation, LSTMN-W64 restricts the states presented to the
attention calculation by slicing the recent portion of the tapes. Earlier
hidden and memory states are not discarded from the training computation
graph. Tapes reset at every sequence batch; they do not carry context between segmented sequences. The intervention therefore bounds the number of states accessed by
attention at each recurrent step; it does not claim that the complete
training-state storage becomes $O(W)$. This distinction is important when
interpreting the measured peak-memory results.

The Transformer baseline uses multi-head self-attention and sinusoidal
positional encoding following the general Transformer formulation
\cite{Vaswani2017Attention}, with four pre-normalized layers, four attention
heads, a feed-forward dimension of 1024, and GELU activation. A causal
attention mask is applied for WikiText-2 language modeling. The causal mask
is disabled for SST-2 classification, allowing bidirectional self-attention
across the input sequence.

The architectures use the same embedding and hidden dimensions but are not
strictly parameter matched. On WikiText-2, LSTM, Transformer, and the two
LSTMN configurations contain 9,605,375, 11,711,743, and 9,274,879 trainable
parameters, respectively. The tied WikiText-2 embedding/output parameter matrix contains 8,519,424 parameters, approximately 91.9\% of the LSTMN total; this is a small recurrent-core workload. On SST-2, the corresponding counts are 4,846,850,
6,953,218, and 4,516,354. LSTMN-W64 has exactly the same parameter count as
full-history LSTMN within each task. LSTM and Transformer are therefore used
as contextual architecture baselines; the parameter-matched comparison is
between the two LSTMN memory-span configurations.

\subsection{Datasets and training configurations}
\label{subsec:tasks-data}

WikiText-2 word-level language modeling \cite{Merity2017WikiText} and SST-2 binary sentiment classification \cite{Socher2013SST,Wang2019GLUE} use a common word-level tokenizer across architectures within each task. WikiText-2 uses a training vocabulary with minimum frequency three, reused for validation and test data, and a contiguous token stream segmented at $L\in\{64,128,256,512,1024\}$. The 256-dimensional input embedding and output projection are tied.

SST-2 uses a training vocabulary with minimum frequency one. Inputs are truncated to 64 tokens and right-padded; non-padding hidden states are mean pooled using the same mask for all encoders, then passed through dropout and a linear two-class head.

\label{subsec:protocol}

All models use Adam \cite{Kingma2015Adam}, learning rate $10^{-3}$, cross-entropy loss, and two loader workers. Gradient clipping uses maximum norm 0.25 for WikiText-2 and 1.0 for SST-2.

The eager sweep follows float32 execution without automatic mixed precision, \texttt{torch.compile}, deterministic algorithms, or custom fused LSTMN kernels. The implementation controls explicitly change history storage and backward execution (Section~\ref{subsec:final-controls}). Transformer uses \texttt{torch.nn.TransformerEncoderLayer} without an explicitly selected attention backend. The source enables cuDNN benchmarking when deterministic execution is disabled. Runtime TF32 flags, application clocks, power limits, and driver version were not archived for the eager sweep. The implementation benchmark additionally records those execution settings; the measurement strata are retained separately.

The main WikiText-2 sweep fixes $B=32$ and varies $L\in\{64,128,256,512,1024\}$ with seeds 0--4, two measured trials per completed seed, and retained OOM outcomes. The V100 batch study fixes $L=512$, varies $B\in\{8,16,32,64\}$, and uses seeds 0--2 at all feasible points.

SST-2 uses V100, $B=64$, maximum length 64, and seeds 0--2. Every model receives four total optimization epochs with the same training split and optimizer: one unmeasured epoch and three measured epochs. Final validation accuracy is taken after the third measured epoch. Sweep configurations run in a fixed structured order with short pauses. Possible thermal and clock drift is discussed in Section~\ref{subsec:limitations}.

\subsection{Execution strategies and correctness}
\label{subsec:extension-protocol}\label{subsec:final-controls}
We distinguish two independent choices: the history accessible to attention (full or W64) and the way that history is stored and differentiated. The implementation comparison uses three execution strategies:
\begin{itemize}
\item \textbf{Eager:} recurrent states are accumulated as execution proceeds, and history tensors are repeatedly constructed for attention. Standard automatic differentiation records the operations needed for backward execution.
\item \textbf{Buffered-saved:} hidden, cell, and projected states are written to preallocated tapes and read through views. A custom backward accumulates tape adjoints while retaining the attention intermediates needed for gradients.
\item \textbf{Buffered-recompute:} the same tape organization is used, but attention intermediates are reconstructed during backward execution instead of retained.
\end{itemize}
All three preserve the sequential recurrence and the chosen history set. The buffered intervention changes storage and backward execution together; its measured effect is not attributed to an isolated copying operation. It supports first-order gradients and does not introduce a fused attention kernel.

The grid fixes $B=32$, hidden dimension 256, a 33,279-word output head, float32 Adam at $10^{-3}$, and gradient clipping at 0.25. Eager and buffered-saved are evaluated at $L=128,512$; buffered-recompute is evaluated at $L=512$. Two histories and seeds 0--2 give 30 conditions per platform. Full/W64 pairs share identical initialization hashes; condition order is randomized within seed/length blocks. The 180-s PDU implementation benchmarks and the 90-s wattmeter length sweep are analyzed as separate measurement protocols; their absolute values are not pooled. Matrix-multiplication TF32 is disabled, and source versions, device state, and execution settings are retained with each run.

Correctness is checked before performance is interpreted. Sixteen float32/float64 CPU cases and finite-difference gradient checking are followed by eight realistic-shape parity cases on each GPU platform. Outputs, input gradients, and parameter gradients must agree with eager execution at relative tolerance $2\times10^{-4}$ and absolute tolerance $2\times10^{-5}$. Separate $L=1024$ feasibility checks report whether execution completes; short pilot timings and operator profiles are diagnostic, not energy measurements.

\subsection{Energy measurement and metrics}
\label{subsec:energy-measurement}

Physical whole-node power is obtained from OmegaWatt through Grid'5000 Kwollect's \texttt{wattmetre\_power\_watt} metric \cite{Delamare2021Kwollect}. On-demand collection is enabled through the OAR monitoring tag. Sample counts are stored for each interval; audited 90 s trials at $L=512$ retain approximately 9,000 timestamped samples.

Power integration uses the execution interval $[t_0,t_1]$ recorded by the measurement wrapper; the training routine synchronizes CUDA before returning to the wrapper for the final timestamp. After a 12 s waiting time for data availability, Kwollect records are sorted, filtered to the interval, and integrated by the trapezoidal rule without synthetic endpoints. The waiting time is excluded from execution energy. Independently, NVML samples board power every 0.2 s and integrates it over the same boundaries. The sequence-length benchmark records the NVML aggregate over visible boards. Implementation and fixed-budget comparisons instead sample physical GPU~0. We distinguish these scopes when interpreting the device-level results.

The eager WikiText-2 sweep uses a 20-step warm-up excluded from energy measurement, then two measured trials per seed. Each trial lasts at least 90 s, cycling the already encoded in-memory token stream if necessary. These are time-bounded execution trials, not dataset epochs.

Table~\ref{tab:idle-baseline} summarizes the three complementary components of the study. Each measurement block uses its own physical idle reference: 90 s for the eager sweep and at least 180 s before and after the implementation and quality measurements. Idle-corrected energy is energy above that measured reference. Per-execution idle values are documented in the Supplementary Material (Online Resource~1).

\begin{table}[htbp]
\caption{Energy-measurement protocols for the three experimental components.}
\label{tab:idle-baseline}
\centering\small
\begingroup
\setlength{\tabcolsep}{4pt}
\renewcommand{\arraystretch}{1.25}
\begin{tabular*}{\textwidth}{@{\extracolsep{\fill}}>{\raggedright\arraybackslash}p{.24\textwidth}>{\raggedright\arraybackslash}p{.30\textwidth}>{\raggedright\arraybackslash}p{.27\textwidth}>{\centering\arraybackslash}p{.09\textwidth}@{}}
\toprule
\textbf{Experiment} & \textbf{Energy measured during} & \textbf{Idle observation} & \textbf{Seeds} \\
\midrule
Sequence-length benchmark & Two trials of at least \textbf{90 s} each & \textbf{90 s before} each block & \textbf{5} \\
\addlinespace[3pt]
Implementation comparison & Two trials of at least \textbf{180 s} each & At least \textbf{180 s before and after} each execution & \textbf{3} \\
\addlinespace[3pt]
Fixed-budget training & \textbf{20 epochs}, including optimization, validation, and checkpoint writing & At least \textbf{180 s before and after} each execution & \textbf{3} \\
\bottomrule
\end{tabular*}
\endgroup
\par\vspace{5pt}
\begin{minipage}{\textwidth}\footnotesize\raggedright
\textit{Note:} Seed counts are per configuration. Each seed defines a separate initialization; the two benchmark trials are repeated measurements within that initialization. Idle observations are outside the measured execution interval. Detailed idle references are provided in Online Resource~1.
\end{minipage}
\end{table}

Idle-corrected node and NVML energy are not additive: the former subtracts the complete node baseline, including idle GPUs; the latter integrates absolute power of the monitored boards. SST-2 instead measures three complete training epochs after one unmeasured optimization epoch, with no 90 s floor. Each epoch uses aligned meter and NVML intervals; elapsed time and physical sample counts are retained.

\label{subsec:metrics}

For the retained physical-meter samples $(t_k,P_k)$ inside the execution interval $[t_0,t_1]$, raw whole-node energy is estimated by
\begin{equation}
E_{\mathrm{node}}=\sum_{k=1}^{n-1}\frac{P_k+P_{k+1}}{2}(t_{k+1}-t_k).
\label{eq:node-energy}
\end{equation}
No endpoint samples are synthesized. The idle-corrected view subtracts the block-specific idle reference over the full execution duration:
\begin{equation}
E_{\mathrm{node,corr}}=\max\!\left(0,E_{\mathrm{node}}-\bar P_{\mathrm{idle}}(t_1-t_0)\right).
\label{eq:idle-corrected-energy}
\end{equation}
Raw node energy is the primary measure of the electrical cost of operating the reserved machine. Idle-corrected energy expresses cost above the observed idle reference, rather than a component-level attribution. The raw integral uses retained samples, while idle subtraction uses the full execution duration; the Supplementary Material (Online Resource~1) gives the endpoint-sensitivity analysis. GPU telemetry is integrated separately and is not added to node energy. This separation matters on eight-GPU hosts, where one training worker uses only part of the reserved node.

Energy per token (WikiText-2) or per sample (SST-2) divides measured energy by the exact number processed inside the aligned interval. Throughput divides that count by elapsed time. SST-2 pairs final validation accuracy with mean measured training energy per sample; it is not an energy-to-convergence comparison. NVML GPU-board energy integrates the independently sampled monitored-board aggregate over the same interval.

For counted tokens $N$ and elapsed execution time $T$, the effective mean power $\bar P_{\mathrm{eff}}=E_{\mathrm{node}}/T$ and throughput $r=N/T$ give
\begin{equation}
e_{\mathrm{node}}=\frac{E_{\mathrm{node}}}{N}=\frac{\bar P_{\mathrm{eff}}}{r}.
\label{eq:energy-throughput}
\end{equation}
This accounting identity separates changes in power and work rate. For asynchronously sampled PDU feeds, $\bar P_{\mathrm{eff}}$ uses their summed integrated energy and the same execution duration, rather than a separately averaged feed-power statistic. Idle subtraction supplies a reference-relative view, not an exact physical allocation of host and workload power.

Peak PyTorch allocated GPU memory is recorded with \texttt{torch.cuda.max\_memory\_allocated()}, divided by $2^{20}$ for MiB in tables. It excludes reserved-memory peaks and other device allocations. Raw whole-node energy is primary; idle-corrected node and NVML quantities are complementary, non-additive views.

Each implementation benchmark uses two trials of at least 180~s and at least 180~s of idle observation before and after. Every PDU feed must cover at least 98\% of the interval with no sample gap above 3~s. Independent integration checks energy, source mapping, exact token counts, and GPU telemetry. All 30 primary conditions pass on each platform, together with six separate-session A100 anchors. Detailed feed diagnostics and execution provenance are retained in the Supplementary Material (Online Resource~1).

\subsection{Replication and statistical analysis}
\label{subsec:reproducibility}
Initialization seeds define independent model executions; repeated benchmark trials are nested measurements. The length sweep uses five seeds, and implementation and fixed-budget comparisons use three. The implementation estimator pools trial energy and tokens within each execution before averaging J/token across seeds. The length sweep averages its two trial-level values within each seed. These protocol-specific estimators are retained rather than pooling the two benchmark sets.

The primary history effect is the ratio of seed means, $R=\bar e_{\mathrm{W64}}/\bar e_{\mathrm{full}}$. A ratio below one indicates lower W64 energy per token. Length-scaling intervals use 20,000 independent seed-level resamples at each length. Matched implementation comparisons enumerate all 27 paired seed-block resamples and report their 2.5th--97.5th percentiles as descriptive intervals. Sample SDs and individual seed points accompany the means. With three seeds, these intervals summarize observed sensitivity rather than establish equivalence or a precise population effect.

Initialization matching controls starting parameters, not hardware noise. Allocation sessions remain separate identifiers, and execution repeats do not add initialization seeds. Six matched A100 seed-0 anchors assess separate-session sensitivity; corresponding V100 controls and trace-selection details are retained in the Supplementary Material (Online Resource~1). Neither resampling nor SDs incorporate instrument calibration error.

\subsection{Compiled-read, checkpointing, and node-use controls}
\label{subsec:resource-controls-protocol}
We distinguish the buffered implementation from two controls that retain the reference history stacks. The first compiles the attention read with \texttt{torch.compile}, using dynamic shapes and full-graph capture of that read. The recurrent loop remains explicit. The second combines the compiled read with non-reentrant activation checkpointing, which reconstructs intermediates during backward execution. Both controls use full history and W64 at $L=512$, $B=32$, with seeds 0--2 on each platform. Each seed contributes two measured trials of at least 180 s after excluded warmup. Forward outputs, input gradients, and parameter gradients are checked against eager execution at relative tolerance $2\times10^{-4}$ and absolute tolerance $2\times10^{-5}$. Only parity-checked executions enter the comparison.

The batching control holds $L=512$ fixed and varies $B$ from 8 to 64 on V100. We retain out-of-memory outcomes because the largest feasible batch is itself part of the practical cost trade-off. Comparisons of accessible history in the primary grid nevertheless keep batch size fixed; a larger feasible batch is reported as a separate operating-point benefit.

For node-use measurements, we compare one worker with eight concurrent independent single-GPU workers, one per device. Each worker uses $L=512$ and $B=32$; workers in an execution share the specified initialization seed. We integrate node energy once and divide by their aggregate processed tokens. These workers are neither a distributed training run nor eight independent quality replicates. The before/after idle intervals and PDU acceptance rules remain unchanged. Complete-node energy therefore has the same physical boundary in the one- and eight-worker cases. The comparison measures how useful concurrent work amortizes that cost, without assigning host consumption to individual devices.

\subsection{Predictive quality and complete training cost}
\label{subsec:quality20-protocol}
We evaluate predictive quality using a fixed 20-epoch WikiText-2 protocol, with $L=512$, $B=32$, seeds 0--2, and the data split, optimizer, dimensions, clipping, and dropout specified above. The recurrent-attention backend is buffered-saved, chosen before examining quality outcomes. LSTM uses two layers, Transformer four causal pre-normalized layers with four heads, and LSTMN one layer. The comparison holds the training protocol fixed while retaining each model's architecture and parameter count.

Each execution completes 2,520 optimization updates and 41,287,680 training tokens without early stopping or optimization warmup. Validation follows every epoch; the earliest checkpoint with minimum validation loss is selected and evaluated once on the held-out test split. All four models use Gemini-1 and three initialization seeds, producing twelve primary executions. Execution flags and source hashes match across the selected sessions. The protocol measures outcomes under a common budget rather than individually tuned convergence.

The continuous cost interval includes optimization, validation, and checkpoint writing, and excludes setup, idle observations, and final test evaluation. Each displayed checkpoint prefix independently satisfies the same duration, coverage, and gap gates; short invalid prefixes are unavailable rather than extrapolated. All twelve complete-run intervals pass independent raw integration. Recorded checkpoint selection and checksums are verified separately from local electrical reintegration. The Supplementary Material (Online Resource~1) identifies the exact executions, idle references, and additional node-specific evidence.

\section{Results}\label{sec:results}


\subsection{Sequence-length scaling in eager execution}
\label{subsec:results-length-scaling}

\begin{figure}[htbp]
\centering
\includegraphics[width=\textwidth]
{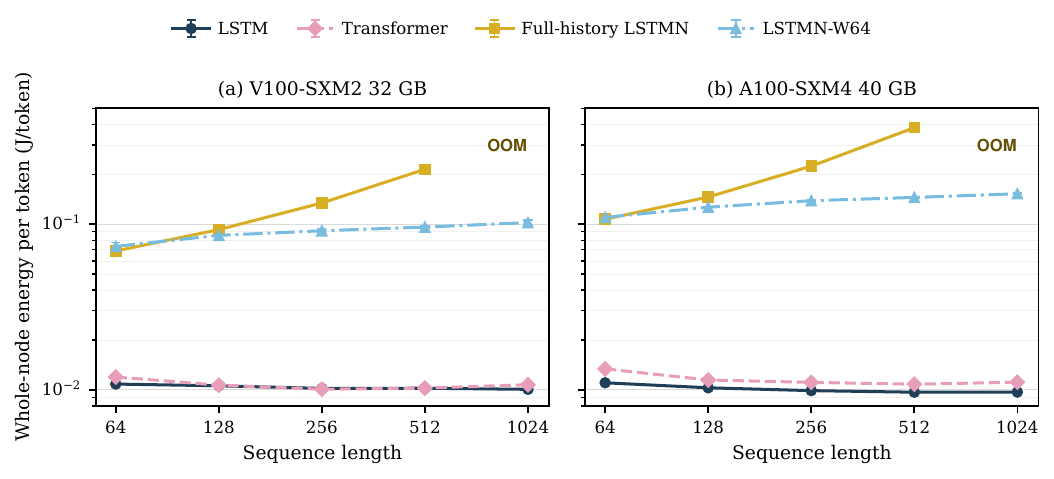}
\caption{Reference eager whole-node energy per token versus sequence length. Panels show V100 and A100 at $B=32$; markers and error bars are five-seed means and SDs. Full-history LSTMN is OOM at $L=1024$.}
\label{fig:energy-per-token}
\end{figure}

We first examine how sequence length affects energy per token and throughput under eager execution at $B=32$. Figure~\ref{fig:energy-per-token} shows the physical node-energy measurements; Tables~\ref{tab:scaling-ratio-ci} and \ref{tab:energy-per-token} quantify their scaling and absolute cost.

To quantify uncertainty in the headline changes, Table~\ref{tab:scaling-ratio-ci} reports ratios of unrounded means and seed-level bootstrap intervals. Independent resampling at the two sequence lengths avoids interpreting a shared initialization seed as paired hardware noise. These intervals describe observed run variability, conditional on the recorded operating conditions.

\begin{table}[htbp]
\centering
\caption{Whole-node energy-per-token scaling ratios at $B=32$, with percentile 95\% bootstrap CIs from 20,000 independent seed-level resamples ($n=5$ per length).}
\label{tab:scaling-ratio-ci}
\begingroup
\fontsize{10.5}{13}\selectfont
\renewcommand{\arraystretch}{1.3}
\begin{tabular*}{\textwidth}{@{\extracolsep{\fill}}llccc@{}}
\toprule
\textbf{Platform} & \textbf{History} & \textbf{Lengths} & \textbf{Ratio} & \textbf{95\% CI} \\
\midrule
V100 & Full history & 64--512 & 3.109 & [2.989, 3.231] \\
A100 & Full history & 64--512 & 3.565 & [3.501, 3.648] \\
V100 & W64 & 64--1024 & 1.391 & [1.319, 1.468] \\
A100 & W64 & 64--1024 & 1.388 & [1.345, 1.423] \\
\bottomrule
\end{tabular*}
\endgroup
\end{table}

Quadratic attended work per sequence corresponds to linear attended work per token at fixed batch size. Descriptive affine fits $e(L)=a+bL$ to the four full-history mean energy-per-token values give $(a,b)=(0.05022,3.217\times10^{-4})$ on V100 and $(0.06730,6.136\times10^{-4})$ on A100, with $R^2=0.9993$ and 0.99998, respectively. The intercept is in J/token and the slope in J/token per unit sequence length. These finite-range fits are consistent with a fixed cost plus length-dependent work; four lengths do not identify an asymptotic energy law or isolate its implementation mechanism.

\begin{table}[htbp]
\caption{WikiText-2 whole-node energy per token at $B=32$. Values are mean (SD) across five seeds, in J/token. SDs below $10^{-4}$ are shown as $<10^{-4}$; OOM denotes memory failure.}
\label{tab:energy-per-token}
\centering
\begingroup
\fontsize{10}{12}\selectfont
\setlength{\tabcolsep}{3pt}
\renewcommand{\arraystretch}{1.3}
\begin{tabular*}{\textwidth}{@{\extracolsep{\fill}}rcccc@{}}
\toprule
\multicolumn{5}{c}{\textit{(a) NVIDIA V100-SXM2 32 GB}} \\
\midrule
\textbf{Length $L$} & \textbf{LSTM} & \textbf{Transformer} & \shortstack{\textbf{Full-history}\\\textbf{LSTMN}} & \textbf{LSTMN-W64} \\
\midrule
64 & 0.0108 (0.0001) & 0.0120 ($<10^{-4}$) & 0.0689 (0.0021) & 0.0734 (0.0043) \\
128 & 0.0106 (0.0001) & 0.0107 (0.0002) & 0.0926 (0.0031) & 0.0855 (0.0041) \\
256 & 0.0102 (0.0002) & 0.0101 (0.0003) & 0.1342 (0.0045) & 0.0912 (0.0025) \\
512 & 0.0102 (0.0002) & 0.0102 (0.0002) & 0.2141 (0.0086) & 0.0960 (0.0018) \\
1024 & 0.0101 (0.0002) & 0.0107 (0.0002) & OOM & 0.1021 (0.0036) \\
\bottomrule
\end{tabular*}
\par\vspace{8pt}
\begin{tabular*}{\textwidth}{@{\extracolsep{\fill}}rcccc@{}}
\toprule
\multicolumn{5}{c}{\textit{(b) NVIDIA A100-SXM4 40 GB}} \\
\midrule
\textbf{Length $L$} & \textbf{LSTM} & \textbf{Transformer} & \shortstack{\textbf{Full-history}\\\textbf{LSTMN}} & \textbf{LSTMN-W64} \\
\midrule
64 & 0.0110 ($<10^{-4}$) & 0.0134 ($<10^{-4}$) & 0.1071 (0.0024) & 0.1099 (0.0040) \\
128 & 0.0103 ($<10^{-4}$) & 0.0115 ($<10^{-4}$) & 0.1457 (0.0048) & 0.1265 (0.0010) \\
256 & 0.0099 (0.0001) & 0.0111 ($<10^{-4}$) & 0.2237 (0.0060) & 0.1385 (0.0028) \\
512 & 0.0097 ($<10^{-4}$) & 0.0108 ($<10^{-4}$) & 0.3817 (0.0051) & 0.1449 (0.0018) \\
1024 & 0.0097 ($<10^{-4}$) & 0.0111 ($<10^{-4}$) & OOM & 0.1525 (0.0014) \\
\bottomrule
\end{tabular*}
\endgroup
\end{table}

Table~\ref{tab:energy-per-token} gives the underlying energy values. LSTM and Transformer energy per token remains comparatively stable across the tested lengths. Full-history LSTMN instead consumes 0.0689 J/token at $L=64$ and 0.2141 J/token at $L=512$ on V100, a $3.11\times$ increase. On A100 it rises from 0.1071 to 0.3817 J/token, a $3.57\times$ increase. At $L=512$, its energy per token is approximately $20.9\times$ that of either baseline on V100, and $39.4\times$ that of LSTM and $35.3\times$ that of Transformer on A100. These are contextual comparisons; the baselines are not parameter matched.

Full-history LSTMN fails at $L=1024$ in all five attempts on both platforms; the other configurations complete the sweep. The higher raw A100 energy is a complete-platform result whose interpretation depends on boundary (Section~\ref{subsec:results-boundary}).

With full-history access, each recurrent step scores all preceding states, yielding $O(L^2)$ attended positions over the sequence. This does not establish a quadratic electrical-energy law: energy also depends on execution efficiency and node power. Transformer attention likewise has quadratic arithmetic complexity, but exposes more parallel work across positions. The contrast motivates testing accessible history directly within the same recurrent cell.

\subsection{Accessible history and training memory}
\label{subsec:results-windowing}

LSTMN-W64 changes only the history accessible to attention. At $L=64$, the bound is non-binding: both configurations see the same states, and their small energy difference is treated as run and implementation variation.

In the dedicated-wattmeter eager sweep, later steps score at most 64 states once $L>64$. At $L=512$, the observed whole-node energy per token changes from 0.2141 to 0.0960 J/token on V100 (55.2\%) and from 0.3817 to 0.1449 J/token on A100 (62.0\%). From $L=64$ to $L=1024$, LSTMN-W64 energy increases only $1.39\times$ on each platform, reaching 0.1021 and 0.1525 J/token, respectively.

The attended-position count changes from $O(L^2)$ to $O(LW)$, linear in sequence length for fixed $W$. The shallower eager energy curve accompanies changes in both attended work and history materialization. It does not isolate their contributions or establish an electrical scaling law; Section~\ref{subsec:buffered-results} tests the dependence on execution.

\begin{figure}[htbp]
\centering
\includegraphics[width=\textwidth]
{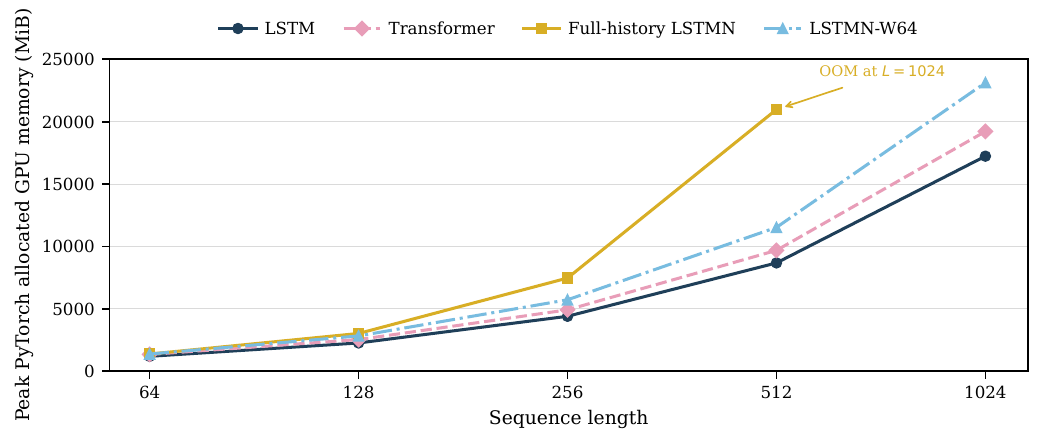}
\caption{Reference eager peak PyTorch allocated memory versus sequence length on V100 ($B=32$). Full-history LSTMN is OOM at $L=1024$ on both platforms. Supplementary Section~S3 gives both platforms in MiB.}
\label{fig:memory-scaling}
\end{figure}

The reference eager memory evidence supports this interpretation (Figure~\ref{fig:memory-scaling}). At $L=512$, full-history LSTMN allocates about 20.5 GiB versus 11.3 GiB for LSTMN-W64, a 45.0\% reduction. The bounded configuration completes $L=1024$ at about 22.6 GiB on both platforms, where full-history LSTMN fails. Detailed allocations are retained in Supplementary Section~S3. Earlier tape states remain in the training graph, so this intervention bounds attention access rather than total training storage.

Bounding history limits scaling pressure but leaves a substantial absolute overhead: at $L=512$, LSTMN-W64 still uses approximately $9.4\times$ the LSTM energy per token on V100 and $15.0\times$ on A100.

\FloatBarrier
\subsection{Removing repeated history materialization}
\label{subsec:buffered-results}

\begin{figure}[htbp]\centering\includegraphics[width=\textwidth]{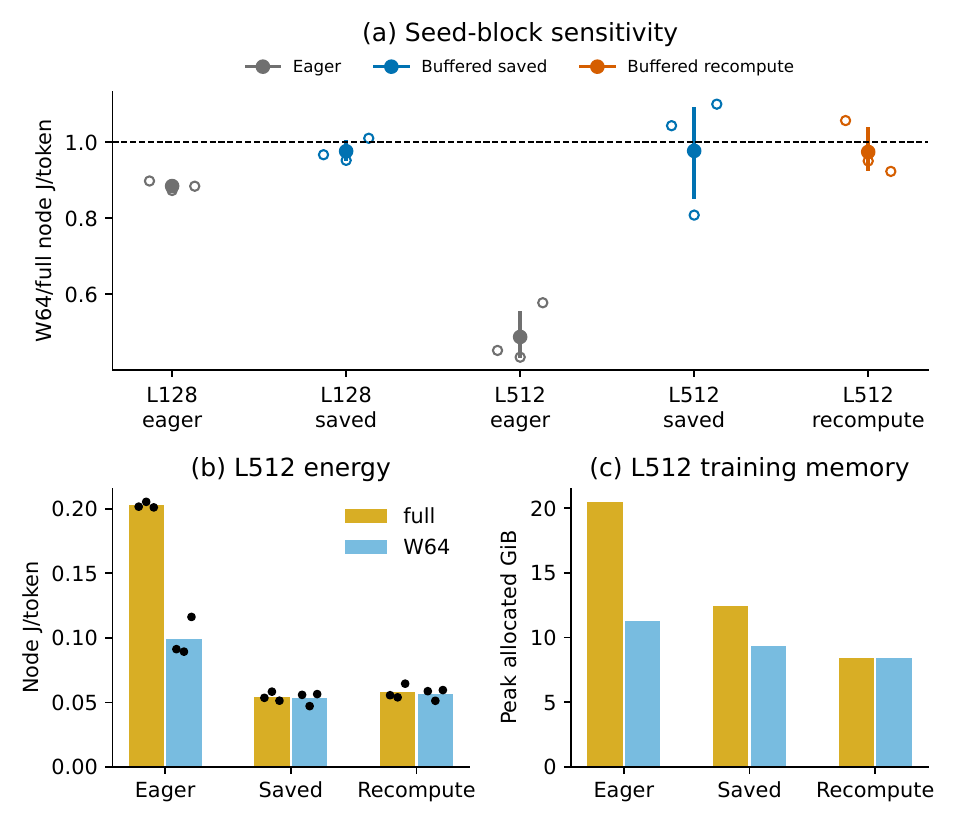}
\caption{V100 buffered execution controls. (a) Ratio of seed-mean energy with descriptive seed-block intervals: gray is eager, blue buffered-saved, and orange buffered-recompute; hollow points are the three seed ratios. (b) Mean energy at $L=512$, with individual seed points; yellow denotes full history and light blue W64, as in the model-comparison figures. (c) Peak allocated memory. Each full/W64 comparison uses the same initialization and backend. Eager and buffered results are implementation-specific; allocation identities and session controls are retained in the Supplementary Material (Online Resource~1).}
\label{fig:buffered}\end{figure}

In the separate PDU-metered V100 controls, the eager W64/full ratio at $L=512$ is 0.488; buffered-saved and buffered-recompute give 0.977 and 0.974 (Figure~\ref{fig:buffered}). Their descriptive intervals cross one. These measurements show that the large eager advantage does not transfer unchanged to the tested buffered regime, rather than establish equal energy or the absence of a history effect.

On V100 at $L=128$, eager W64/full energy is 0.884; buffered-saved gives 0.976. This smaller-length result independently shows that changing execution reduces the observed window effect. Matched full/W64 pairs define the history contrast; allocation-level sensitivity and pair selection are documented in the Supplementary Material (Online Resource~1).

On A100, the corresponding $L=512$ W64/full ratios are 0.392 for eager execution, 0.969 for buffered-saved, and 0.978 for buffered-recompute. At $L=128$, the eager ratio is 0.878 and the saved ratio is 0.994. The buffered ratios at $L=512$ correspond to modest measured reductions of 3.1\% and 2.2\%, rather than the 60.8\% eager reduction. Separate-allocation A100 seed-0 anchors differ by at most 1.2\%. V100 buffered anchors instead change by 5.1--13.9\% in absolute magnitude relative to their earlier values, exceeding the 2--3\% mean buffered history differences. These anchors repeat initializations, not independent seeds, and do not isolate a causal session effect. Thus the small differences are descriptive; session-independent buffered savings are not established.

The power/throughput decomposition describes the operating points. On V100 at $L=512$, eager full/W64 throughput averages 4,122/8,596 tokens/s at effective node power 835/838 W. Buffered-saved gives 16,343/15,904 tokens/s at 886/839 W; recompute gives 15,366/14,902 tokens/s at 885/838 W. Buffering therefore narrows the history contrast while accelerating both configurations. Power is observed, not locked. Equation~\ref{eq:energy-throughput} holds per execution; separately averaged power and throughput do not define an exact group-level identity.

On A100, buffered-saved full/W64 throughput averages 23,752/24,015 tokens/s, with effective node power of 1,579/1,547 W. Compared with the eager rates of 4,090/10,487 tokens/s, buffering accelerates both histories and sharply narrows their throughput difference. The modest within-backend energy difference therefore arises at a different power--throughput operating point from the eager comparison.

\FloatBarrier
Table~\ref{tab:buffered} reports the corresponding seed-mean costs and descriptive intervals.
\begin{table}[t]
\caption{Implementation controls on V100 and A100: means across three initialization seeds. Each seed pools two valid trials. Energy is whole-node J/token. The W64/full interval is the 2.5th--97.5th percentile of all 27 paired seed-block bootstrap resamples; it is descriptive, not an equivalence interval.}
\label{tab:buffered}\centering
\begingroup
\fontsize{9.5}{12}\selectfont
\renewcommand{\arraystretch}{1.25}
\begin{tabular*}{\textwidth}{@{\extracolsep{\fill}}rlrrrr@{}}\toprule
\textbf{$L$} & \textbf{Execution} & \textbf{Full J/token} & \textbf{W64 J/token} & \textbf{Ratio} & \textbf{Interval} \\\midrule
\multicolumn{6}{c}{\textit{NVIDIA V100-SXM2 32 GB}} \\
128 & Eager & 0.0914 & 0.0809 & 0.884 & [0.875, 0.895] \\
128 & Buffered-saved & 0.0450 & 0.0439 & 0.976 & [0.955, 1.001] \\
512 & Eager & 0.2027 & 0.0989 & 0.488 & [0.439, 0.551] \\
512 & Buffered-saved & 0.0544 & 0.0531 & 0.977 & [0.856, 1.087] \\
512 & Buffered-recompute & 0.0580 & 0.0565 & 0.974 & [0.928, 1.034] \\
\midrule
\multicolumn{6}{c}{\textit{NVIDIA A100-SXM4 40 GB}} \\ 
128 & Eager & 0.1454 & 0.1277 & 0.878 & [0.874, 0.881] \\
128 & Buffered-saved & 0.0617 & 0.0613 & 0.994 & [0.984, 1.004] \\
512 & Eager & 0.3735 & 0.1463 & 0.392 & [0.388, 0.394] \\
512 & Buffered-saved & 0.0665 & 0.0644 & 0.969 & [0.961, 0.979] \\
512 & Buffered-recompute & 0.0722 & 0.0706 & 0.978 & [0.975, 0.981] \\

\bottomrule\end{tabular*}\endgroup
\end{table}

Memory still changes materially. At $L=512$, saved-mode full/W64 peaks are 12,749/9,594 MiB, compared with 20,975/11,529 MiB in eager execution. Recompute uses 8,627 MiB for both histories. The memory benefit of the window consequently depends on which intermediates are retained for backward execution. Both buffered recompute configurations also finish the separate $L=1024$ feasibility check; this is seed-0 feasibility evidence only.

Operator profiling provides a software-level explanation: two profiled updates invoke \texttt{aten::stack} 3,072 times in eager full history and W64, versus two calls in each buffered mode. These counts come from two instrumented updates after one warmup. They confirm removal of repeated stacking but do not quantify physical transfers or assign a fraction of measured energy to copying alone.

\FloatBarrier
\subsection{Predictive quality under a fixed training budget}
\label{subsec:quality20-results}
The twelve Gemini-1 executions provide three initialization seeds per model under the same 20-epoch budget. Table~\ref{tab:quality20} places the recurrent-attention intervention beside the contextual baselines. Test perplexities are $161.05\pm1.85$ for LSTM, $141.26\pm1.35$ for Transformer, $191.87\pm1.29$ for full history, and $187.48\pm0.95$ for W64 (sample SD, three seeds). W64 has lower observed test perplexity than full history in each seed; the mean difference is 4.40 perplexity points. The difference is an observed fixed-budget quality outcome for segmented sequences; long-context retrieval is a separate evaluation task.

\begin{figure}[htbp]\centering\includegraphics[width=\textwidth]{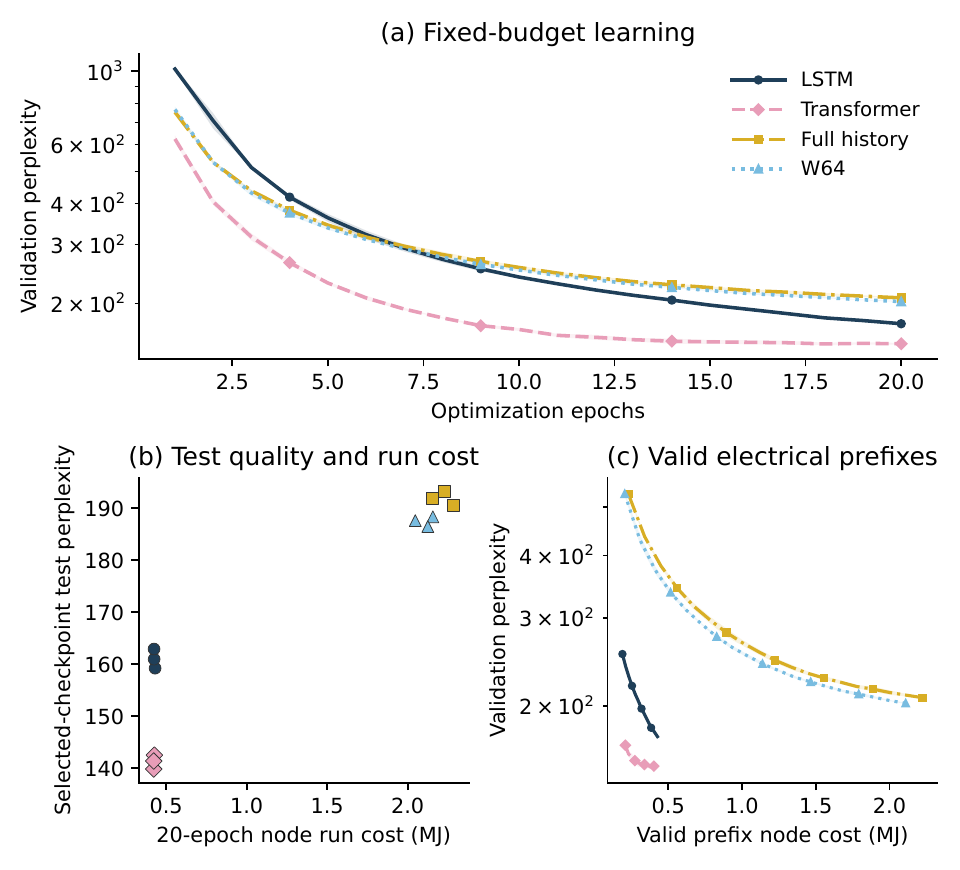}
\caption{Fixed-budget language-model comparison. (a) Mean validation trajectories and sample SD across three seeds. (b) Individual test perplexity and full run cost; all points use Gemini-1 and three points per model represent the three initialization seeds, identified individually in Online Resource~1. (c) Mean cost and validation perplexity at checkpoints whose electrical prefixes are independently accepted for all three seeds; sample SD in perplexity is shown. Connections guide the eye and do not estimate target-crossing times. The first recurrent-attention prefix and several fast-baseline prefixes are too short for valid energy.}
\label{fig:quality20}\end{figure}

\begin{table}[htbp]
\caption{Fixed 20-epoch WikiText-2 comparison on Gemini-1. Every entry is mean $\pm$ sample SD across initialization seeds 0--2. Each model has three complete executions. Time and node energy cover optimization, validation, and checkpoint writing; setup, idle observations, and final test evaluation are excluded.}
\label{tab:quality20}\centering
\begingroup
\fontsize{10}{12}\selectfont
\renewcommand{\arraystretch}{1.25}
\begin{tabular*}{\textwidth}{@{\extracolsep{\fill}}lrrr@{}}\toprule
\textbf{Model} & \textbf{Test perplexity} & \textbf{Time (min)} & \textbf{Node energy (MJ)} \\\midrule
LSTM & $161.05\pm1.85$ & $6.846\pm0.005$ & $0.4269\pm0.0036$ \\
Transformer & $141.26\pm1.35$ & $6.306\pm0.003$ & $0.4238\pm0.0024$ \\
Full history & $191.87\pm1.29$ & $40.748\pm1.168$ & $2.2234\pm0.0655$ \\
W64 & $187.48\pm0.95$ & $41.327\pm1.451$ & $2.1096\pm0.0562$ \\
\bottomrule\end{tabular*}\endgroup
\end{table}
\FloatBarrier
Figure~\ref{fig:quality20} shows the validation trajectories and the single-node quality--energy points for the same fixed-budget comparison.

LSTM and Transformer require approximately 6--7 minutes for 20 epochs, versus approximately 40--43 minutes for recurrent attention. Both contextual baselines attain lower observed test perplexity and lower measured node run cost on Gemini-1. The models share the data split and optimizer settings, while retaining their own layer structures and parameter counts. The comparison therefore describes performance under a common budget, rather than the best individually tuned result for each architecture. Both baseline implementations remain much faster under this matched protocol despite the improved recurrent-attention backend.

The W64/full ratio of observed mean run cost is 0.949, a descriptive difference of 5.1\%. Seeds 0 and 1 use same-allocation full/W64 pairs, with ratios 0.919 and 1.000; seed 2 pairs executions from different allocations and gives 0.930. Mean run time is 41.33 minutes for W64 and 40.75 minutes for full history. Table~\ref{tab:quality20} retains all preselected executions, but this design does not demonstrate a session-independent training-energy difference. Complete-run costs include validation and checkpoint writing and remain distinct from benchmark and training-only costs.

The final validation epoch improves perplexity by 1.97--2.40\% for LSTM, 0.54--1.57\% for full history, and 1.06--1.37\% for W64. These configurations select epoch 20 for every seed. Transformer selects epochs 20, 20, 18. We report the fixed-budget outcomes without treating 20 epochs as a common convergence point or extending the protocol in response to test results.

\FloatBarrier
\subsection{Implementation and node-use controls}
\label{subsec:practical-controls}\label{subsec:results-boundary}\label{subsec:results-quality-energy}
The controls in Section~\ref{subsec:resource-controls-protocol} test how the history comparison changes when execution and useful node work are varied. Table~\ref{tab:practical-controls} summarizes their principal energy ratios; the full seed-level results are retained in Supplementary Material (Online Resource~1).

Compiling the read alone leaves a large full/W64 energy difference on both platforms. Checkpointing also retains that difference, even though it reduces retained training memory. In contrast, the buffered implementation in Figure~\ref{fig:buffered} removes repeated history construction and uses an explicit backward pass. The distinction between these interventions explains why a saving observed for one backend cannot simply be transferred to another.

\begin{table}[htbp]
\caption{Implementation and node-use controls at $L=512$, $B=32$. Energy entries are ratios of three-seed means. Compiled-read and checkpointed execution retain the reference history stacks. The eight/one ratio uses node energy per aggregate token. These controls have their own execution blocks; they are not pooled with the buffered or quality measurements.}
\label{tab:practical-controls}\centering
\begingroup
\fontsize{10}{12}\selectfont
\renewcommand{\arraystretch}{1.25}
\begin{tabular}{@{}p{.39\textwidth}p{.29\textwidth}rr@{}}\toprule
\textbf{Control} & \textbf{Measured ratio} & \textbf{V100} & \textbf{A100} \\\midrule
\multicolumn{4}{l}{\textit{History contrast within each execution strategy}} \\
Compiled attention read & W64/full energy & 0.429 & 0.388 \\
Read + checkpointing & W64/full energy & 0.405 & 0.392 \\
\addlinespace[3pt]\multicolumn{4}{l}{\textit{Node-use contrast within each history}} \\
Eight workers, full history & Eight/one energy & 0.201 & 0.152 \\
Eight workers, W64 & Eight/one energy & 0.187 & 0.155 \\
\bottomrule\end{tabular}\endgroup
\end{table}

Batching provides a second route to lower energy per token. On V100, increasing the eager full-history batch from 8 to 32 reduces this cost by 74.7\%, with throughput increasing from about 980 to 3,889 tokens/s. W64 also completes batch 64, where full history runs out of memory; its energy per token is 85.5\% below its batch-8 value. This benefit combines a smaller history with a larger feasible batch. We therefore hold batch size fixed in the primary history comparison and report the batch sweep separately.

The occupancy control addresses the cost of using only one device on a complete GPU node. With eight workers, node energy per aggregate token is 79.9--81.3\% lower on V100 and 84.5--84.8\% lower on A100 than with one worker. Aggregate full-history throughput increases from 4,039 to 28,495 tokens/s on V100 and from 4,061 to 32,968 tokens/s on A100. The improvement comes from spreading node consumption over more useful work. It does not mean that an individual training run uses proportionally less device energy. For deployment, this makes resource use a separate decision from model and backend selection.

Checkpointing also changes the memory limit. At $L=512$, it reduces full-history allocated memory from about 20,975 to 8,690 MiB, and full history and W64 both complete the seed-0 $L=1024$ feasibility check on the two platforms. The eager out-of-memory point is therefore a property of that execution strategy. Supplementary Material (Online Resource~1) provides the full backend, batching, occupancy, and feasibility results, including variability across seeds.

The supplementary SST-2 control uses inputs of at most 64 tokens, so W64 excludes no history. Full and W64 both achieve 81.54\% validation accuracy; LSTM achieves 83.49\% with lower training energy. This contextual result is not evidence for the quality effect of active history truncation.

\FloatBarrier
\section{Discussion}\label{sec:discussion}
\subsection{History access, execution, and useful work}
\label{subsec:discussion-mechanism}
The experiments separate three decisions that are often combined in an energy comparison: how much history the model reads, how the implementation stores and differentiates that history, and how much useful work occupies the node. In eager execution, restricting history improves throughput and reduces both energy per token and allocated memory. With preallocated tapes on both platforms, the observed mean energy differences are much smaller in the tested regime, although the saved-intermediate version still uses less memory with W64. Recomputation changes the memory trade-off again.

The practical implication is to evaluate history restrictions after choosing an appropriate execution strategy. A large saving against an eager baseline does not establish the same saving against a more efficient implementation. The operator profiles support this explanation by showing that repeated history stacking is removed. Because the buffered intervention also changes backward execution, the measurements describe the combined implementation rather than assign an energy fraction to one operation.

Node use matters at a different level. Larger feasible batches increase useful work per unit time, while concurrent workers amortize complete-node consumption across devices. These effects should be reported alongside model-level changes when an experiment reserves an entire accelerator host. A model can require fewer operations yet provide little electrical saving if useful throughput and node power change together.

The language-model comparison adds the quality dimension. Under the same 20-epoch budget, LSTM and Transformer reach lower test perplexity than either recurrent-attention configuration and finish much sooner. W64 reaches lower observed test perplexity than full history in all three completed seeds. We interpret these as outcomes of the specified training budget; they do not establish preservation of long-context retrieval or replace model-specific tuning.

\subsection{Scope and generalization}
\label{subsec:limitations}
The design compares accessible history and execution strategy at $B=32$ and hidden dimension 256. Buffered energy measurements cover $L=128,512$; $L=1024$ checks establish feasibility only. They do not establish the history effect at larger lengths, hidden sizes, or batches. Launch overhead and arithmetic work are plausible regime-dependent factors, but their separate energy contributions are not identified. The three-seed implementation comparisons retain nested trials and session identifiers; descriptive intervals characterize observed variability. They do not establish equivalence when a ratio spans one. Whole-node energy and GPU telemetry answer complementary questions and are reported as distinct, non-additive boundaries. Node-specific electrical costs retain their measurement strata rather than imply a hardware-generation ranking.

The structured eager sweep cannot separate thermal or clock drift from condition order; its TF32 flags and clock/power-limit state were not archived. The supplementary Gemini-2 training-only campaign has idle references around 550 W, versus roughly 770 W on Gemini-1. The cause is unknown. That Gemini-2 evidence is excluded from Table~\ref{tab:quality20}; its absolute energy is not pooled with Gemini-1 or used to infer accelerator-generation efficiency.

The quality comparison uses a common 20-epoch budget and shared hyperparameters, with validation-selected checkpoints and once-only held-out evaluation. Its conclusions concern these word-level models and segmented sequences. Larger models, task-specific long-context retrieval, individually tuned training schedules, mixed precision, and fused recurrence kernels are natural extensions. Continuing improvement at the final epoch makes the reported outcomes fixed-budget comparisons rather than claims of common convergence. Allocated memory measures retained training state; it does not by itself quantify physical memory traffic.

\section{Conclusion}\label{sec:conclusion}
We measured how accessible history affects the training cost of recurrent attention and tested how that effect changes with execution. In the eager implementation, full-history energy per token rises by 3.11--3.57 times between sequence lengths 64 and 512 on V100 and A100. At $L=512$, W64/full ratios change from 0.488 in eager execution to 0.977 with buffered-saved execution and 0.974 with recomputation on V100; on A100 the corresponding ratios are 0.392, 0.969, and 0.978. The large eager advantage therefore does not transfer unchanged to the tested buffered regime. The small buffered mean differences are not established as session-independent savings. Memory remains a benefit whose size depends on the backward strategy.

Batching and concurrent use of the GPU node provide additional reductions in energy per useful token. Fixed-budget language-model training places the recurrent-attention results beside faster LSTM and Transformer baselines with lower observed test perplexity. Taken together, the results support a practical sequence for energy evaluation: distinguish the model's history access from implementation overhead, measure the relevant physical boundary, and report useful work and predictive quality alongside energy.

\backmatter

\bmhead{Acknowledgements}

This research was supported by the National Center for Scientific and
Technical Research (CNRST), Morocco, under the PhD-Associate Scholarship
(PASS) program.

Experiments presented in this paper were carried out using the Grid'5000
testbed, supported by a scientific interest group hosted by Inria and
including CNRS, RENATER, and several universities and other organizations
(see \url{https://www.grid5000.fr}).

\section*{Declarations}

\bmhead{Funding}
This research was supported by CNRST, Morocco, under the PASS program.

\bmhead{Competing interests}
The authors declare no competing interests.

\bmhead{Ethics approval and consent to participate}
Not applicable.

\bmhead{Consent for publication}
Not applicable.

\bmhead{Data availability}
WikiText-2 and SST-2 are publicly available from the sources cited in this
article. The experimental wattmeter, NVML, runtime, throughput, and memory
records supporting this study are supplied in the reproducibility archive (Online Resource~2). The archive distinguishes retained raw traces from reference summaries whose individual wattmeter timestamps were not recovered.

\bmhead{Code availability}
The source code, fixed protocols, configuration files, and offline analysis scripts are supplied in Online Resource~2 with integrity checks and independent electrical reintegration. Datasets and retained model checkpoints are not redistributed; dataset sources and checkpoint-verification records are identified in the archive.

\bmhead{Supplementary information}
Online Resource~1 provides detailed protocols, supporting results, and execution provenance. Online Resource~2 supplies code, retained measurement evidence, analysis inputs, and the offline verifier.

\bmhead{Author contributions}
I.E. developed the experimental methodology and software, conducted the
experiments and analysis, and drafted the manuscript. M.Z. and C.T. supervised
the work and contributed to the methodology and interpretation of results.

\bibliography{refs}
\end{document}